\documentclass[conference]{IEEEtran}
\IEEEoverridecommandlockouts
\usepackage{cite}
\usepackage{amsmath,amssymb,amsfonts}
\usepackage{amsthm}
\usepackage{algorithm}
\usepackage{algpseudocode}
\usepackage{graphicx}
\usepackage{textcomp}
\usepackage{xcolor}
\usepackage{multirow}
\usepackage{booktabs}
\usepackage[hidelinks]{hyperref}

\theoremstyle{definition}

\usepackage{bm}

\def\BibTeX{{\rm B\kern-.05em{\sc i\kern-.025em b}\kern-.08em
    T\kern-.1667em\lower.7ex\hbox{E}\kern-.125emX}}
\begin{document}
\bstctlcite{IEEEexample:BSTcontrol}

\title{TailSafe: Avoiding Conditional-Tail Loss in User-Level Differentially Private HPC Job Traces \thanks{\copyright~2026 IEEE. Personal use of this material is permitted. Permission from IEEE must be obtained for all other uses, in any current or future media, including reprinting/republishing this material for advertising or promotional purposes, creating new collective works, for resale or redistribution to servers or lists, or reuse of any copyrighted component of this work in other works. Accepted for publication at the 2026 IEEE International Conference on Big Data (BigData).}}

\author{
\IEEEauthorblockN{Jiheon Choi}
\IEEEauthorblockA{\textit{Department of Artificial Intelligence} \\
\textit{Ajou University}\\
Suwon, Republic of Korea \\
unidev@ajou.ac.kr}
\and
\IEEEauthorblockN{Minjun Ko}
\IEEEauthorblockA{\textit{Department of Military Digital Convergence} \\
\textit{Ajou University}\\
Suwon, Republic of Korea \\
rhalswns0303@ajou.ac.kr}
\and
\IEEEauthorblockN{Sangyoon Oh}
\IEEEauthorblockA{\textit{Department of Artificial Intelligence} \\
\textit{Ajou University}\\
Suwon, Republic of Korea \\
syoh@ajou.ac.kr}
}

\maketitle

\begin{abstract}
Historical high-performance computing (HPC) job traces support runtime prediction and scheduling research, but releasing them can expose repeated user behavior. For this reason, we study a reusable synthetic job-history release under differential privacy. We show that privacy alone does not ensure preserving conditional runtime information required by predictive backfill scheduling. In the histogram pipeline, the conventional $3\sigma$ post-noise threshold is large relative to sparse long-runtime cells and systematically reduces high-quantile coverage across nine HPC traces. This loss increases reservation violations in EASY backfilling. For instance, at $q=0.99$, the median reservation-violation rate is $0.334$ with the conventional release, compared with $0.015$ for the confidential history. To address this issue, we introduce TailSafe, a threshold-free post-processing method that retains non-negative noisy counts and controls output size using an already-private noisy total. TailSafe preserves the same user-level $\varepsilon$ guarantee and privacy budget, maintains high-quantile coverage, and reduces the median reservation-violation rate to $0.000$ at $q=0.99$, where predictions are largely capped at requested walltimes. The same failure pattern remains visible with a learned runtime predictor. These results show that post-processing for private HPC trace release should be evaluated against the downstream conditional information it must preserve, rather than by whole-distribution similarity alone.
\end{abstract}

\begin{IEEEkeywords}
Differential Privacy, Synthetic Data, HPC Job Traces, Data Utility, Backfill Scheduling
\end{IEEEkeywords}
\section{Introduction}
Historical HPC job traces are critical to scheduling research, including workload characterization, runtime prediction, and rigorous comparison of resource-management techniques. However, traces from modern production systems remain difficult to share. Public releases enable reproducible evaluation across computing facilities~\cite{FEITELSON20142967}. Evaluating across multiple systems is important because findings from one workload or system may not generalize to others~\cite{amvrosiadis2018diversity}. Despite this need, job histories from leadership-class and production HPC systems remain scarce in public archives, largely because of privacy concerns.

The privacy risk primarily stems from repeated user behavior rather than from user identifiers alone. A user may submit many jobs with recurring combinations~\cite{ora2025runtime} of submission time, requested processor count, requested walltime, queue, and runtime. Removing the user identifier does not remove these recurring patterns or their correlations, which can still expose user-specific activity. Moreover, because these patterns form across multiple jobs submitted by the same person, protecting each job independently does not address the relevant disclosure risk. Therefore, the appropriate unit for protection is the user. Additionally, a reusable release requires a formal user-level privacy guarantee, not identifier removal alone.

Differential privacy provides this formal protection, but privacy alone does not ensure that a released trace remains useful for downstream research. Solorzano et al.~\cite{hpc2025dp} recently demonstrated that differential privacy can be applied to HPC trace analysis and sharing, and that selected aggregate statistics and machine-learning tasks can retain utility after privacy-preserving transformation. Their results establish the feasibility of private HPC trace analysis. However, what remains unclear is whether a reusable user-level private job history preserves the workload characteristics required by later predictive tasks. To examine this question, we consider a release-and-reuse setting in which an HPC center publishes one user-level differentially private synthetic job-history table, and a downstream researcher uses only that table to construct a runtime estimator for future jobs.

Backfill scheduling~\cite{tsafrir2007backfilling} is particularly sensitive to runtime tail information in such a release. The scheduler uses runtime estimates to predict job completion times, set reservations, and decide which waiting jobs to backfill. Recent tail-aware evaluation shows that job-average prediction metrics can obscure a small subset of jobs with disproportionate scheduling impact, and that changing runtime estimates for such jobs can alter waiting-time and backfilling outcomes in EASY replay~\cite{xiao2026tare}. Thus, runtime estimates for even a small subset of jobs can affect scheduler decisions.

For the predictive-runtime consumer studied here, the critical information is the conditional upper runtime tail within pre-execution job classes. EASY backfilling normally relies on requested walltimes, but a long-standing research direction replaces those requests with system-generated runtime predictions to improve backfilling opportunities~\cite{mu2002utilization, tsafrir2007backfilling}. In that setting, runtime underestimation and overestimation have different scheduling costs. A prediction that is too low can cause an executing job to outlive its estimate and interfere with the reservation of the head-of-queue job, whereas a prediction that is too high primarily reduces a possible backfill opportunity. Therefore, recent work has focused on conservative predictions that may operate at a high conditional quantile of runtime rather than at the conditional mean or median. Losing information about rare long-running jobs can shorten conservative runtime predictions by hours. Such underestimates can cause backfilled jobs to overlap outstanding reservations and change subsequent backfill decisions.

This scheduling requirement may not be captured by whole-distribution similarity metrics. Such metrics measure differences between released and confidential distributions over all records. They primarily reflect the bulk of the workload, treat over- and under-representation symmetrically, and give little weight to rare long-running jobs because they account for only a small fraction of the records. A scheduler, by contrast, is affected by the duration of the resulting prediction error and the reservations that error can disturb. Thus, information that has little effect on an aggregate similarity release metric can still have a substantial effect on scheduling decisions. A release may appear similar to the confidential history as a whole while no longer supporting the conservative conditional quantiles that predictive backfill scheduling requires.

We find that positive post-noise thresholding can remove the conditional-tail information required for conservative runtime estimates. At $\varepsilon=2$ and $K=100$, the conventional $3\sigma$ threshold is 636 records, whereas nearly all occupied cells contain fewer records. The positive threshold can therefore set sparse long-runtime cells to zero, even when these cells determine high conditional quantiles. Because the histogram is already user-level differentially private before thresholding, this loss is introduced by optional post-processing rather than by the privacy mechanism itself.

To address this issue, we introduce \textbf{TailSafe}, which removes the positive threshold and controls the number of synthetic records using a noisy total already included in the release. In a nutshell, both operations are post-processing, so TailSafe preserves the same user-level $\varepsilon$ guarantee and privacy budget while avoiding the output-size inflation caused by naive threshold removal.

\begin{itemize}
\item \textbf{Diagnosis}: We identify a mismatch between count-based private-release post-processing and the one-sided conditional quantity used by predictive backfill scheduling. Our analysis shows that the positive threshold consistently reduces future-job high-quantile coverage across the evaluated traces.

\item \textbf{Consequence}: We show that whole-distribution similarity, future-job coverage, and scheduling safety can rank the same releases differently. We further show that the conditional-tail loss leads to unsafe scheduling decisions in EASY replay and remains visible when a runtime predictor is trained on the released data. These results show that an aggregate distributional similarity alone does not capture the one-sided utility loss experienced by the scheduler. 

\item \textbf{Method}: We introduce TailSafe, which removes the positive threshold and controls output mass using information already in the private release, while preserving the same user-level $\varepsilon$ guarantee and privacy budget. 
\end{itemize}

The rest of the paper is organized as follows: Section~\ref{sec:background} defines the user-level private histogram release, EASY backfilling, and the coverage measure $c(q)$, and states the one-sided design objective. In Section~\ref{sec:method}, we introduce TailSafe, a threshold-free post-processing technique, and present its two variants and privacy guarantee. In Section~\ref{sec:eval}, we describe the experimental setup (traces, temporal split, and baselines) and report results evaluating TailSafe. We also review prior work on private releases of HPC traces in Section~\ref{sec:related}. Finally, in Section~\ref{sec:discussion}, we discuss the implications of sharing HPC traces, and in Section~\ref{sec:conclusion}, we conclude.

\section{Background and Problem Formulation}
\label{sec:background}
\subsection{User-level differentially private release}
\label{sec:release-pipeline}
Differential privacy (DP)~\cite{dwork2006differential} bounds how much the output distribution can change when records of a single unit are added or removed. Typically, the $\varepsilon$ parameter controls the bound, with smaller values providing stronger protection. However, this paper protects users, unlike record-level DP, which protects a single record in a table; i.e., our user-level DP guarantee covers all of a user's jobs together. Our histogram-based tabular data release, especially job-record history under user-level DP, consists of the following three operations:

\noindent \textbf{Contribution bounding.} 
The histogram-based approach limits each user to at most $K$ records, selected by an attribute-independent stable hash so selection cannot per se favor short or long jobs.

\noindent \textbf{Noise addition.} 
Counts are perturbed by the Laplace mechanism. The release publishes $L$ histograms over the bounded records. More specifically, histogram $\ell$ receives budget $\varepsilon_\ell$ with $\sum_\ell \varepsilon_\ell = \varepsilon$, and because one user's $K$ records can change each histogram's count vector by at most $K$ in $\ell_1$, histogram $\ell$ is released as:

$$\widehat h_\ell(c) = h_\ell(c) + \mathrm{Lap}\!\left(\frac{K}{\varepsilon_\ell}\right)$$ 

Under the even split $\varepsilon_\ell = \varepsilon / L$ used here, the noise scale is $b = KL/\varepsilon$ and its standard deviation: 

$$\sigma = \frac{\sqrt{2} K L}{\varepsilon}$$ 

At $\varepsilon = 2$, $K = 100$, and $L = 3$, the resulting noise standard deviation is approximately $212$ records.

\noindent \textbf{Post-processing.}
The release pipeline first clips negative noisy counts to zero. Prior DP synthesizers, including NIST-MST~\cite{McKenna_Miklau_Sheldon_2021} and PrivSyn~\cite{zhang2021privsyn}, use a $3\sigma$ threshold to filter or merge low-frequency values in noisy one-way marginals. Motivated by this practice, the conventional release applies a threshold of $\tau = 3\sigma$ to the fixed-domain joint histogram: $\tilde n_c = \bar n_c$ if $\bar n_c \ge \tau$ and $0$ otherwise, where $\bar n_c = \max(0, \hat n_c)$.

\subsection{EASY backfilling and conditional runtime quantiles}
\label{sec:backfill-background}

EASY backfilling~\cite{lifka1995anl} reserves resources for the head-of-queue job and then allows later jobs to run early when they can finish without delaying that reservation. To make this decision, the scheduler needs a runtime estimate for each job to determine whether a waiting job fits into an available time slot.

The estimated runtime is frequently provided by users as the requested walltime, which is often a conservative upper bound. This conservativeness stems from the fact that users may request more time than needed to avoid job termination when the requested limit is reached. However, requested walltime can be substantially larger than actual runtime, reducing the set of jobs that appear to fit into available backfill slots. In this way, runtime prediction can create additional backfill opportunities, but an underestimate may leave a backfilled job running when the resources reserved for the head-of-queue job are required.

Here, we denote $x$ as the pre-execution attributes (e.g., requested processor count) of a job, $y$ as its actual runtime, and $w$ as its requested walltime. Writing $\mathrm{cell}(x)$ for the public covariate bucket associated with $x$, a scheduler operating at quantile $q$ uses: 

$$
\hat y_q(x) =
\min\Bigl(
    w,
    Q_q[y \mid \mathrm{cell}(x)]
\Bigr).
$$

We note that the value $q$ is the operating quantile. A lower value gives a tighter estimate (i.e., more aggressive). A higher value covers more future jobs and reduces the risk of exceeding the estimate. We additionally note that actual future coverage may not equal the nominal value $q$, since the conditional quantile is learned from historical data and evaluated after a temporal split. 

\subsection{Global similarity versus high-quantile preservation}
\label{sec:similarity}
We separate three metrics for evaluating released traces as follows: 

\emph{Global distributional similarity.} This metric is conventionally used for measuring similarity between original and synthetic dataset. Specifically, the similarity measures whether the released and confidential traces are close when their overall runtime distributions are compared. We use the Kolmogorov--Smirnov distance and coarse total-variation distance. 

\emph{High-quantile preservation.} This property measures whether a released trace (i.e., synthesized) retains the upper conditional runtime information available in the confidential history (i.e., original). For source $s$, we define coverage at operating quantile $q$ as: 

$$
c_s(q) =
\Pr[y \leq \hat y_q^{(s)}(x)],
$$

Here, the probability is calculated on future jobs that source $s$ did not observe. The change relative to the confidential trace is

$$
\Delta c_s(q) = c_s(q)-c_{\mathrm{conf}}(q).
$$

A negative value at a high operating quantile indicates that the source provides less upper-tail coverage than the confidential history. We compare against $c_{\mathrm{conf}}(q)$ rather than requiring $c_s(q)=q$, because finite samples, covariate bucketing, requested-walltime clipping, and temporal shift affect the confidential predictor as well.

\emph{Scheduling safety.} Let $v_s(q)$ be the fraction of protected reservations violated when predictions from source $s$ are used, and let $b_s(q)$ be the fraction of jobs that are backfilled. A released trace maintains the confidential scheduling outcome when it does not substantially increase $v_s(q)$ at a comparable $b_s(q)$.

\begin{figure}[t]
\centering
\includegraphics[width=\columnwidth]{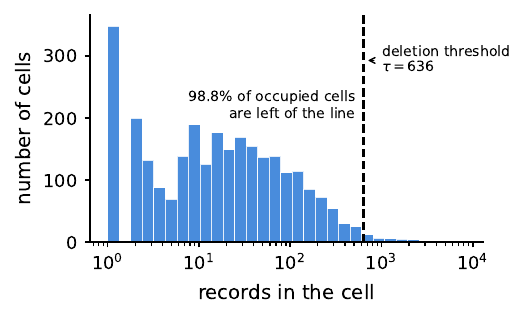}
\caption{Distribution of occupied cell counts across nine HPC job traces before noise addition. The vertical line indicates the conventional $3\sigma$ threshold ($\tau \approx 636$) at $\varepsilon=2$, $K=100$, and $L=3$.}
\label{fig:cells}
\end{figure}

Within a covariate bucket, the longest-runtime cell holds a median of 5 records against 15 for a typical occupied cell, while $\tau = 3\sqrt{2}KL/\varepsilon$ depends on the release configuration rather than the observed cell counts. At $\varepsilon = 2$, $K = 100$, and $L = 3$, the threshold is approximately 636 records, and 98.8\% of occupied cells contain fewer records before noise addition (see Figure~\ref{fig:cells}).

\subsection{Design objective and requirements}
\label{sec:objective}
Unlike conventional data synthesis methods, our objective is to release a synthetic dataset to support runtime prediction for backfill scheduling rather than improving distributional distance. To achieve this objective, we use post-processing that aims to avoid reducing high-quantile coverage below the coverage available from the confidential trace (i.e., the original coverage). It should also not increase reservation violations while maintaining a comparable backfill rate.

To take into account this objective, our proposed release is designed to meet the following requirements:
\begin{itemize}
	\item Preserve the high conditional runtime quantiles used at conservative scheduling operating points.
	\item Retain the original user-level privacy guarantee. 
	\item Remain compatible with the same histogram-based predictor and replay pipeline used for the suppressed release. 
\end{itemize}

At conservative operating quantiles, the release should not reduce the coverage supplied by the confidential trace as follows: 

$$ \Delta c_{\mathrm{release}}(q) = c_{\mathrm{release}}(q)-c_{\mathrm{conf}}(q) \geq 0, \qquad q \geq 0.9. $$

This condition alone does not ensure scheduling efficiency: an overly conservative runtime prediction can increase coverage while reducing backfill opportunities. Therefore, we evaluate operational performance using the reservation-violation rate at a comparable backfill rate.

\section{Private Trace Release By Using Threshold-Free Post-processing}
\label{sec:method}
In this section, we describe \textbf{TailSafe}, a threshold-free post-processing method that preserves high conditional runtime quantiles while maintaining the same user-level privacy guarantee.

\begin{figure*}[htb]
	\centering
	\includegraphics[width=\linewidth]{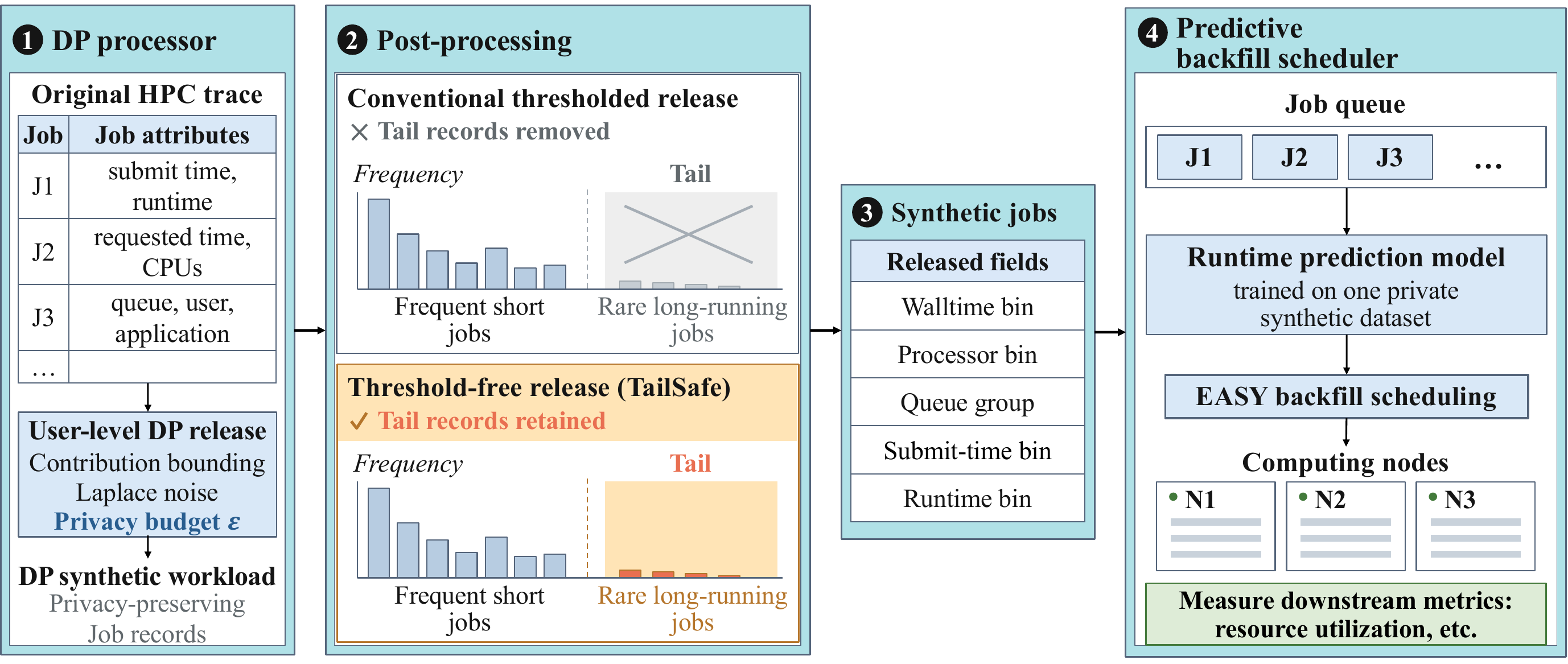}
	\caption{TailSafe release-and-reuse pipeline. After per-user contribution bounding and Laplace perturbation, the conventional release applies a positive $3\sigma$ threshold, whereas TailSafe applies only nonnegativity clipping. Both variants post-process the same user-level $\varepsilon$-DP histogram output and then sample a synthetic training table.}
\end{figure*}
    
\subsection{What is released}
\label{sec:schema}
Our main objective is to release a synthetic job history table without violating privacy. The synthetic table excludes user identities and contains the following attributes. We construct the table using the same procedure for every histogram-based release:

\begin{itemize}
    \item runtime (24 log-spaced bins on $[1\,\mathrm{s}, W_{\max}^{\mathrm{pub}}]$, where $W_{\max}^{\mathrm{pub}}$ is the public runtime ceiling used to define the histogram)
    \item requested walltime (8 policy-boundary bins)
    \item processors (9 power-of-two bins) from the joint $H_1$
    \item a queue label (8 hashed buckets) from $H_2$
    \item a submit time (128 bins on $[t_0,T_{\mathrm{split}}]$, where $t_0$ is the start of the published collection period and $T_{\mathrm{split}}$ is the public chronological split separating the released history from the held-out future jobs) from $H_3$
\end{itemize}

We adhere to the following rules, as noted below, when releasing the table. Queue and submit time are independent of runtime in the release, because the joint contains only walltime, processors, and runtime. We sample runtime and requested-walltime bins jointly but do not enforce the requested-walltime limit when sampling a runtime value. Therefore, a synthetic runtime may exceed its request. Both consumers cap or kill at the requested limit, as a scheduler would. The synthetic table is used to train runtime models, which are then evaluated on held-out future jobs.

\begin{enumerate}
    \item Post-process the noisy joint $\hat n$ into weights $\tilde n \ge 0$ (threshold, clipping, or projection; \S\ref{sec:nosupp}) and set the row count $n$ from $\tilde n$'s mass, or from the noisy queue total for TailSafe
    \item Draw $n$ joint cells $(w, p, r) \sim \mathrm{Multinomial}(n,\tilde n / \sum \tilde n)$ --- requested-walltime, processor and runtime bin --- and fill each --- runtime log-uniform in its bin, requested walltime uniform, processors uniform and rounded
    \item Draw $n$ queue labels from the clipped $H_2$ and $n$ submit times from the clipped $H_3$ (bin, then uniform within it), each independently of the joint cell, and attach them in order
    \item If any released histogram's post-processed mass is zero, or the noisy queue total rounds below one, the release is empty and is recorded as a failure, never imputed. An empty release is counted as a release failure and is excluded from metrics that require a nonempty synthetic table; empty-release frequency is reported separately.
\end{enumerate}

\subsection{The threshold-free variants} 
\label{sec:nosupp}

Section \ref{sec:objective} requires preserving high conditional quantiles while maintaining the same user-level guarantee, in a form the same predictor and scheduler can consume. The private mechanism already produces noisy counts for the joint cells used by the predictor. Our goal is to retain the nonnegative counts during post-processing. The intervention is only post-processing of the mechanism's output.

TailSafe removes the positive threshold applied after Laplace perturbation, retaining nonnegativity clipping as follows:

$$\tilde n_c = \bar n_c = \max(0,\hat n_c)$$

We call the resulting release TailSafe. It retains nonnegativity clipping without the positive threshold and proportionally rescales the clipped joint counts to the noisy total from $H_2$. Thus, TailSafe no longer deletes a cell solely because its noisy count falls below the threshold.

The threshold is intended to suppress cells whose noisy counts may be dominated by noise. However, long-runtime cells typically contain fewer records in our traces. Therefore, the positive threshold can remove these cells and shorten conservative conditional quantiles. Therefore, TailSafe retains all nonnegative noisy cells and controls only the total emitted mass, rather than deleting cells according to a positive noise-scaled threshold.

\subsection{Privacy guarantee} 
\label{sec:privacy}

Let $M$ bound each user to $K$ records using the attribute-independent hash and release the $L = 3$ histograms. Each histogram $\ell$ is released with Laplace noise of scale $K / \varepsilon_\ell$ with $\varepsilon_\ell = \varepsilon / L$. This reflects that removing one user changes each count vector by at most $K$ in $\ell_1$, so each release is $\varepsilon_\ell$-DP at the user level, and, by sequential composition, $M$ is pure $\varepsilon$-DP. Every operation after $M$, including thresholding, nonnegativity, the noisy total size estimate, the simplex projection, and row sampling, is a function of $M$'s output and public constants alone, which means that, by post-processing, the conventional release and all three variants carry the identical $\varepsilon$ guarantee at the identical budget. The change evaluated here costs no additional privacy budget.

\section{Evaluation}
\label{sec:eval}
\subsection{Experiment setup}
\noindent\textbf{Implementation and release generation.} 
To generate synthetic job traces with the histogram release pipeline, we implement TailSafe and its variants in Python using NumPy and pandas. We set $K=100$ to limit contributions from each user, then select jobs using an attribute-independent hash of the job identifier. As described in Section~\ref{sec:schema}, we construct the three histograms (i.e., $H_1$, $H_2$, and $H_3$) from the bounded history. We evenly divide the privacy budget across the three histograms: $\varepsilon_\ell=\varepsilon/3$. At the primary setting $\varepsilon=2$, the conventional threshold is $\tau=3\sigma \approx 636$ records. For each trace, privacy budget, and seed, the four histogram-based release variants (i.e., baselines described below) share the same noisy histograms and differ only in post-processing.

We implement the conditional-quantile predictor and EASY replay separately from the release mechanism. We also evaluate the released tables with our previous work, UARP (uncertainty-aware runtime predictor) \cite{choi2026uarp}, adapted with the S-CQR (stratified conformalized quantile regression) \cite{choi2026scqr} runtime predictor. Private-PGM is implemented with \texttt{mbi}~\cite{McKenna_Miklau_Sheldon_2021}. 

\noindent \textbf{Datasets and evaluation protocol.}
We evaluate nine HPC job traces from two public sources: Standard Workload Format traces from the Parallel Workloads Archive~\cite{FEITELSON20142967} and ALCF (Argonne Leadership Computing Facility) \cite{alcf2026data} job logs. 

We split each trace chronologically at 70\% of its collection period. The earlier portion includes the confidential history used to generate private synthetic traces, while the remaining portion contains real future jobs reserved for evaluation. We train or construct runtime predictors using either the confidential history or its private releases. We then evaluate these predictors on the same held-out jobs through EASY backfill replay simulation.

Unless otherwise stated, each histogram-based release is generated with ten paired noise seeds per trace, i.e., giving 90 runs per method. For all experiments, we first take the median over the seed-level results and then report the median across the nine traces. EASY replay, the UARP evaluation, and the threshold sweep in Figure~\ref{fig:threshold} use three paired noise seeds per trace instead.

\noindent\textbf{Baselines.} We compare the following baselines:
\begin{itemize} 
\item \textbf{Confidential history (conf.)}: the original historical data without adopting any privacy techniques. 
\item \textbf{Requested walltime}: a no-release operational baseline in which each future job uses its own requested limit. This baseline is conservative but may sacrifice backfill opportunities. 
\item \textbf{Conventional release (conv.)}: the user-level private histogram pipeline followed by nonnegativity clipping and the conventional $3\sigma$ positive threshold. 
\item \textbf{TailSafe (TS)}: the same noisy histograms as the conventional release, but without the positive threshold. Output mass is controlled using the release's noisy total through proportional rescaling. 
\item \textbf{NoThreshold-Raw (raw)}: a threshold-free ablation that retains the full clipped mass. It separates the effect of retaining sub-threshold cells from the effect of output-size control.
\item \textbf{TailSafe-S (TS-S)}: a threshold-free variant that controls output mass through Euclidean simplex projection rather than proportional rescaling. 
\item \textbf{Private-PGM (pgm)}~\cite{mckenna2019graphical}: a private synthesis baseline that estimates a graphical model from noisy low-dimensional marginals and samples a synthetic table. It uses the same user-level contribution bound and provides $(\varepsilon,\delta)$-DP with $\delta=10^{-6}$.
\end{itemize}

The four histogram-based release variants are post-processing variants of the same user-level $\varepsilon$-DP histogram mechanism and therefore have the same privacy guarantee and privacy budget.

\noindent\textbf{Prediction and scheduling.} 
We use two downstream consumers. The first calculates a conditional runtime quantile from the sampled synthetic records. For a future job with pre-execution attributes $x$, the prediction at operating point $q$ is the conditional quantile defined in Section~\ref{sec:backfill-background}, capped at the job's requested walltime. In our experiments, we use $q\in\{0.5,0.7,0.8,0.9,0.95,0.99\}$. We then use the resulting estimates in EASY backfill replay on the real held-out jobs. A reservation violation occurs when the head-of-queue job starts later than its initially promised start time. Increasing $q$ allows us to examine whether a released history can support more conservative scheduling decisions.

The second consumer is the uncertainty-aware runtime predictor (UARP)~\cite{choi2026uarp,choi2026scqr}. Unlike the aforementioned lookup consumer, this predictor learns a prediction model from the released synthetic records.

\noindent\textbf{Metrics.} 
We evaluate the release and its downstream effects using the following metrics:

\begin{itemize}
\item \textbf{Whole-distribution similarity}: We compare the runtime distributions of the released and confidential traces using the Kolmogorov-Smirnov (KS) distance and coarse total-variation (TV) distance. We also examine the upper tail using absolute log-errors at the 99.9th percentile, tail mass beyond 12 and 48 hours, and maximum runtime. The tail-mass error is undefined when the corresponding reference tail mass is zero.

\item \textbf{High-quantile preservation}: We evaluate future-job coverage $c(q)$ and its difference from the confidential history, $\Delta c(q)$.

\item \textbf{Scheduling}: We examine the reservation-violation rate and backfill rate in EASY replay. We also report utilization, mean wait, under-prediction, and over-prediction as supporting outcomes.

\item \textbf{Release structure}: The number of emitted records, occupied cells, and empty-release frequency.

\item \textbf{Tail origin}: Some released upper-tail mass may come from noise in cells that are empty in the confidential history. We therefore measure the fraction of true upper-tail mass removed by each release and the fraction of released upper-tail mass originating from these empty cells. We also restrict the release to cells occupied in the confidential history to distinguish retained information from noise. The upper tail consists of joint cells whose runtime bins lie strictly above the bin containing the 90th-percentile runtime of the confidential history. The same cutoff is applied across all covariate buckets.
\end{itemize}

Here, a histogram's \emph{mass} refers to the sum of its counts. Depending on the release approach, we determine the number of synthetic records from the post-processed joint-histogram mass or the noisy queue total.

\subsection{Results}
\noindent \textbf{Applying the positive threshold reduces high-quantile coverage across all nine traces.} 
Table~\ref{tab:coverage} isolates each stage of the histogram pipeline. Based on the results, we confirm that contribution bounding and Laplace perturbation do not produce the systematic high-quantile loss observed in the final release. In contrast, applying the positive threshold after noise decreases coverage on every trace at every reported operating point. At $q=0.99$, thresholding reduces the median per-trace coverage by 0.082. This is consistent with Fig.~\ref{fig:cells}: the conventional threshold is much larger than the counts of the sparse long-runtime cells that determine a conservative conditional quantile.

\begin{table}[t]
\caption{Achieved coverage $c(q)$ by pipeline stage and release, median over the nine traces, $\varepsilon = 2$. For all $k/n$ entries, $n$ excludes tied traces.}
\label{tab:coverage}
\centering
\scriptsize\setlength{\tabcolsep}{2.5pt}
\begin{tabular}{lrrrr}
\toprule
 & $q=0.80$ & $q=0.90$ & $q=0.95$ & $q=0.99$ \\
\midrule
raw history & 0.739 & 0.824 & 0.847 & 0.866 \\
after contribution bound & 0.762 & 0.824 & 0.855 & 0.867 \\
{}+ noise \& clip \emph{(TailSafe)} & 0.825 & 0.861 & 0.870 & 0.870 \\
\quad raw clip \emph{(NoThr-Raw)} & 0.832 & 0.861 & 0.870 & 0.870 \\
\quad simplex \emph{(TailSafe-S)} & 0.687 & 0.729 & 0.743 & 0.760 \\
{}+ threshold \emph{(conventional)} & 0.658 & 0.700 & 0.726 & 0.747 \\
private-pgm & 0.741 & 0.803 & 0.846 & 0.868 \\
\midrule
\multicolumn{5}{l}{\emph{median per-trace change (traces moved up)}} \\
raw $\to$ bound & $+0.003$ & $+0.004$ & $+0.002$ & $+0.000$ \\
 & 5/9 & 6/8 & 7/9 & 4/7 \\
bound $\to$ noise+clip & $+0.080$ & $+0.037$ & $+0.015$ & $+0.002$ \\
 & 8/9 & 9/9 & 9/9 & 9/9 \\
\textbf{noise+clip $\to$ threshold} & $\bm{-0.126}$ & $\bm{-0.131}$ & $\bm{-0.119}$ & $\bm{-0.082}$ \\
 & \textbf{0/9} & \textbf{0/9} & \textbf{0/9} & \textbf{0/9} \\
\midrule
\multicolumn{5}{l}{\emph{traces below the confidential history}} \\
TailSafe & 1/9 & 0/9 & 0/9 & 0/9 \\
NoThr-Raw & 1/9 & 0/9 & 0/9 & 0/9 \\
TailSafe-S & 8/9 & 9/9 & 9/9 & 9/9 \\
conventional & 8/9 & 9/9 & 9/9 & 9/9 \\
private-pgm & 7/9 & 5/9 & 4/9 & 4/9 \\
\bottomrule
\end{tabular}

\end{table}

\begin{figure}[htb]
    \centering
    \includegraphics[width=0.9\linewidth]{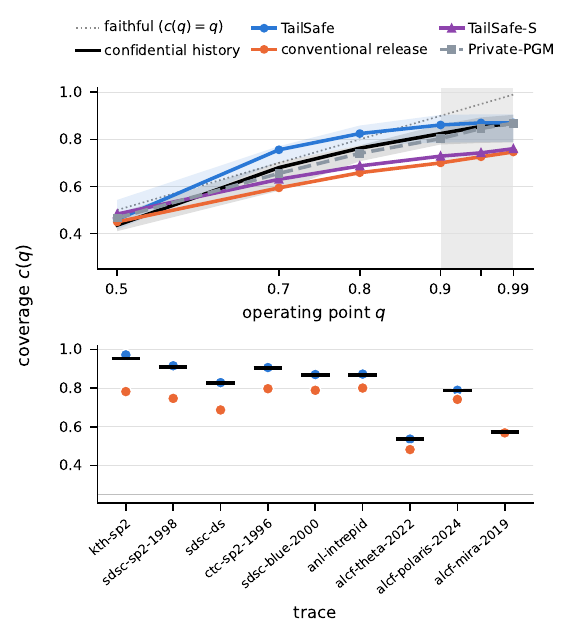}
    \caption{Achieved future-job coverage $c(q)$ at $\varepsilon=2$ across the nine traces. Top: median coverage as a function of the operating quantile $q$, with interquartile ranges shown as bands; the dotted diagonal indicates $c(q)=q$, and the shaded region marks the conservative operating range ($q\geq0.9$). Bottom: per-trace coverage at $q=0.99$, where black horizontal marks denote the confidential-history reference and colored markers denote the private releases. TailSafe remains at or above the confidential-history coverage in the conservative range, whereas the conventional thresholded release remains below it.}
    \label{fig:coverage}
\end{figure}

\noindent \textbf{TailSafe restores high-quantile coverage.}
As shown in Fig.~\ref{fig:coverage}, TailSafe remains on or above the confidential history from $q=0.9$ onward on every evaluated trace. At $q=0.99$, the conventional release is below the confidential history on all nine traces, whereas TailSafe is below it on none. 

The two ablations separate the effect of threshold removal from the effect of output-size control. NoThreshold-Raw follows nearly the same coverage curve as TailSafe despite emitting substantially more records. Thus, the recovery is not simply due to generating a larger table. TailSafe-S behaves much more like the conventional release: simplex projection subtracts a common offset from noisy counts and drives small cells back to zero. In these experiments, proportional rescaling retains conditional-tail coverage, whereas simplex projection reduces it.

\noindent \textbf{TailSafe restores reservation safety at conservative operating points.} 
This coverage difference changes the reservation-violation rate when the scheduler uses high-quantile runtime estimates. At $q = 0.50$ and $q = 0.80$, TailSafe produces higher median reservation-violation rates than the conventional release.

At $q=0.99$, TailSafe is largely capped by the requested walltime. Its lower violation rate relative to the conventional release is already visible at $q=0.9$ (0.054 versus 0.339), at a backfill rate of 0.658. The median capped fraction at $q=0.9$ is also high (98.4\% across traces in the seed-0 diagnostic). At $q=0.99$, the confidential-history predictor violates a median fraction of $0.015$ of protected reservations. The conventional release remains at $0.334$, whereas TailSafe reaches $0$. The conventional release therefore does not become substantially safer as $q$ approaches one: after sparse upper-runtime cells have been deleted, increasing the requested quantile cannot recover information that is no longer present. However, the high walltime-capping rate makes it difficult to attribute this reduction solely to preserving the upper-tail cells. For comparison, requested walltime gives a median violation rate of $0$, a backfill rate of $0.658$, and a mean wait of $358$ minutes; TailSafe has a mean wait of $375$ minutes at $q=0.9$.

\begin{figure}[htb]
    \centering
    \includegraphics[width=\linewidth]{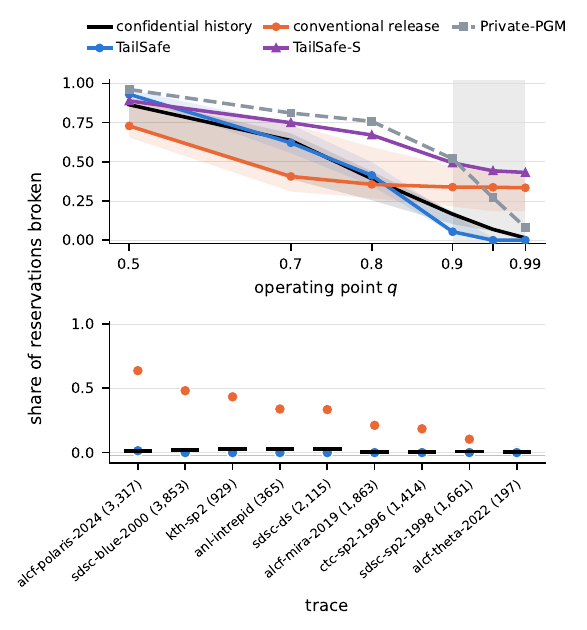}
    \caption{Reservation-violation rate in EASY backfill replay at $\varepsilon=2$ across the nine traces. Top: median fraction of protected reservations violated as a function of the operating quantile $q$, with interquartile ranges shown as bands; the shaded region marks the conservative operating range ($q\geq0.9$). Bottom: per-trace violation rate at $q=0.99$, where black horizontal marks denote the confidential-history reference and colored markers denote the private releases; numbers in parentheses indicate the number of reservation decisions. As $q$ increases, TailSafe follows the confidential-history predictor toward fewer violations, whereas the conventional thresholded release remains substantially higher.}
    \label{fig:frontier}
\end{figure}

\begin{table}[t]
\caption{Reservation-violation rate by operating point, median over the nine traces, $\varepsilon = 2$. For all $k/n$ entries, $n$ excludes tied traces.}
\label{tab:frontier}
\centering  
\footnotesize\setlength{\tabcolsep}{2.5pt}
\begin{tabular}{lrrrrr}
\toprule
 & conf. & conv. & TS & TS-S & pgm \\
\midrule
request & 0.000 & --- & --- & --- & --- \\
$q=0.50$ & 0.864 & 0.729 & 0.930 & 0.888 & 0.961 \\
$q=0.80$ & 0.392 & 0.356 & 0.414 & 0.671 & 0.758 \\
$q=0.90$ & 0.166 & 0.339 & 0.054 & 0.493 & 0.519 \\
$q=0.95$ & 0.069 & 0.338 & 0.000 & 0.443 & 0.271 \\
$q=0.99$ & 0.015 & 0.334 & \textbf{0.000} & 0.432 & 0.082 \\
\midrule
\multicolumn{2}{l}{worse than conf., $q=0.99$} & 9/9 & 0/9 & 9/9 & 6/9 \\
\multicolumn{2}{l}{TS worse, $q=0.99$} & \textbf{0/9} & --- & 0/9 & 0/7 \\
\midrule
backfill, $q=0.9$ & 0.666 & 0.721 & 0.658 & 0.663 & 0.676 \\
backfill, $q=0.99$ & 0.656 & 0.721 & 0.658 & 0.661 & 0.658 \\
wait (min), $q=0.9$ & 353 & 365 & 375 & 547 & 444 \\
pred. capped at request, $q=0.99$ & 0.96 & 0.71 & 1.00 & --- & --- \\
$q=0.99$, $\varepsilon=0.5$ & 0.015 & 0.366 & 0.000 & 0.478 & 0.000 \\
$q=0.99$, $\varepsilon=8$ & 0.015 & 0.099 & 0.000 & 0.075 & 0.072 \\
\bottomrule
\end{tabular}

\end{table}

\noindent \textbf{The learned predictor trained on the conventional release also shows a higher killed-job rate, whereas the predictor trained on TailSafe shows a larger mean-waste error.} 

Table~\ref{tab:uarp} compares the same runtime predictor after training on each released table. In absolute terms, the median killed-job rate is $0.001$ for the confidential-trained predictor, $0.000$ after training on TailSafe, and $0.018$ after training on the conventional release. TailSafe is also closer to the confidential-trained predictor in utilization.

The learned consumer also reveals the cost of retaining sub-threshold cells. TailSafe has substantially larger mean-waste error than the conventional release and is worse on this outcome on all nine traces. Retaining sparse cells protects against under-reservation caused by a missing conditional tail, but retained noise can make a learned predictor overly conservative.

Private-PGM also produces different outcomes for the lookup-based and learned-predictor consumers. Its lookup-based scheduling behavior is less safe than TailSafe because it does not directly preserve the required conditional structure, whereas the learned predictor can recover enough information from its synthetic records to obtain results much closer to TailSafe. 

\begin{table}[t]
\caption{Distance from the confidential-trained predictor when the same predictor is trained on each release, $\varepsilon=2$. Rate metrics are absolute differences, and time-based metrics are absolute log-ratios; values are medians over the nine traces. For all $k/n$ entries, $n$ excludes tied traces.}
\label{tab:uarp}
\centering
\scriptsize
\begin{tabular}{lrrrrr}
\toprule
 & TS & TS-S & conv. & pgm & TS worse \\
\midrule
coverage & \textbf{0.001} & 0.002 & 0.017 & \textbf{0.001} & 3/9 \\
jobs killed & \textbf{0.001} & 0.002 & 0.017 & \textbf{0.001} & 3/9 \\
utilization & \textbf{0.005} & 0.005 & 0.037 & 0.005 & 4/9 \\
mean wait & \textbf{0.545} & 1.034 & 0.672 & 0.621 & 6/9 \\
mean waste & 5.229 & 4.019 & \textbf{2.344} & 4.456 & 9/9 \\
\midrule
mean rank & 1.60 & 2.80 & 3.20 & 2.00 & \\
\multicolumn{6}{l}{\emph{absolute (confidential: 0.001 killed, 0.841 util.)}} \\
jobs killed & 0.000 & 0.000 & 0.018 & 0.000 & \\
utilization & 0.826 & 0.804 & 0.813 & 0.832 & \\
\bottomrule
\end{tabular}

\end{table}

\begin{figure}
    \centering
    \includegraphics[width=\linewidth]{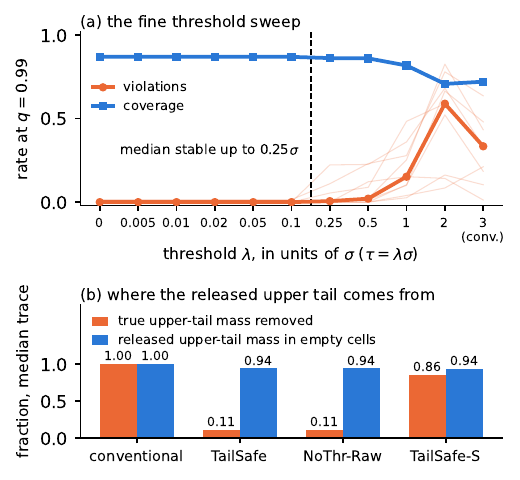}
    \caption{Effect and origin of post-noise thresholding at $\varepsilon=2$. (a) Future-job coverage and reservation-violation rate at $q=0.99$ as the threshold varies as $\tau=\lambda\sigma$. Thin lines show the individual trace results, each aggregated over three noise seeds, and thick lines show the median across the nine traces. The conventional $3\sigma$ setting corresponds to $\lambda=3$. (b) Fraction of confidential upper-tail mass removed by each release and fraction of released upper-tail mass originating from cells that are empty in the confidential history.}
    \label{fig:threshold}
\end{figure}

\noindent \textbf{The failure is caused by the scale of the threshold, not by thresholding itself.} 
Figure~\ref{fig:threshold}(b) shows the removal and origin of upper-tail mass. The conventional release essentially removes all true upper-tail mass, whereas TailSafe preserves most of it. TailSafe also retains substantial noise from truly empty cells. Under the true-cell restriction, median coverage is $0.764$ at $q=0.9$ and $0.823$ at $q=0.99$, compared with $0.861$ and $0.870$ for TailSafe. However, the emitted record count also changes under this restriction, so this comparison does not isolate the effect of retained noise.

Figure~\ref{fig:threshold}(a) further shows that thresholding is not inherently harmful. At smaller thresholds, coverage and reservation-violation rates remain nearly unchanged. Performance begins to degrade only when the threshold becomes large enough to remove sparse true tail cells, while the conventional $3\sigma$ threshold lies well beyond this point. Thus, the failure stems from an overly large threshold that suppresses true tail cells, rather than from thresholding itself. This result suggests a more targeted intervention: use a threshold small enough to remove noise-only cells while preserving the true tail, potentially reducing TailSafe's excess reservation waste.

\noindent \textbf{Whole-distribution similarity does not determine scheduling safety.} As shown in Table~\ref{tab:cost}, we confirm that whole-distribution metrics cannot consistently rank the releases. At $\varepsilon=2$, TailSafe has lower median KS and coarse-TV distances than the conventional release, but larger errors in several extreme-tail summaries, including the p99.9 runtime, tail mass, and maximum runtime. At the same time, TailSafe is substantially safer in the conservative EASY replay. 

KS and TV summarize differences over the released runtime distribution, whereas extreme-tail statistics penalize the additional noisy mass retained by a threshold-free release. Neither identifies whether the particular sparse conditional cells needed by a runtime predictor remain available. Scheduling safety, by contrast, depends on how removing those cells changes the duration estimate for a future job. 

The release-structure results provide an additional control. The conventional release retains very few occupied cells, whereas TailSafe retains a much larger support while keeping its emitted record count close to the intended total. NoThreshold-Raw retains similar support but emits many more records. TailSafe therefore separates the two design choices: preserving the noisy histogram's relative shape is necessary for the conditional tail, while output-mass control prevents threshold removal from simply inflating the released table. 

Overall, the results establish a mismatch rather than a universal ranking of releases. A release can score well under one distributional criterion and still remove the conditional-tail information required by a conservative scheduler. Whole-distribution similarity, high-quantile preservation, and scheduling safety should therefore be evaluated as distinct properties.

\begin{table}[t]
\caption{Distributional cost and release structure, $\varepsilon = 2$, nine traces. For all $k/n$ entries, $n$ excludes tied traces and traces for which the metric is undefined; the 48-h tail-mass error is undefined when the reference tail mass is zero.}
\label{tab:cost}
\centering
\scriptsize
\begin{tabular}{lrrrrr}
\toprule
 & conv. & TS & TS-S & pgm & TS worse \\
\midrule
KS distance & 0.318 & \textbf{0.241} & 0.231 & 0.138 & 2/9 \\
coarse TV & 0.364 & \textbf{0.315} & 0.289 & 0.167 & 5/9 \\
p99.9 error & 3.040 & 3.734 & 3.721 & 3.679 & 8/9 \\
tail mass 12 h & 0.930 & 1.314 & 1.153 & 0.849 & 9/9 \\
tail mass 48 h & 5.465 & 5.953 & 5.878 & 5.482 & 7/7 \\
maximum & 1.665 & 2.654 & 2.653 & 2.575 & 9/9 \\
\midrule
\multicolumn{6}{l}{\emph{release structure}} \\
cells emitted (310 occupied) & 15 & \textbf{888} & 104 & 1728 & \\
records / truth & 0.76 & \textbf{0.99} & 0.99 & 0.99 & \\
empty (of 90 runs) & 11 & \textbf{0} & 0 & 0 & \\
\bottomrule
\end{tabular}

\end{table}

\section{Related Work}
\label{sec:related}

\subsection{Private HPC trace release and Workload synthesis}
Solórzano et al.~\cite{hpc2025dp} introduced a differential-privacy toolset for HPC traces and evaluated private aggregate analyses and selected machine-learning case studies. Raj et al.~\cite{trace2024empirical} compared several non-private, machine-learning-based job-trace generators using statistical and simulation-based scheduling metrics, showing that they can generate broadly realistic synthetic workloads in many settings. These studies examine private HPC trace analysis and synthetic workload generation, respectively. However, neither evaluates whether a reusable user-level DP job history can support conditional runtime prediction and EASY backfilling on future jobs.

\subsection{Marginal-based private synthesis and Post-noise thresholding}
Marginal-based synthesizers preserve a selected statistical view of the confidential data. PrivBayes~\cite{zhang2017privbayes} approximates a high-dimensional distribution using a low-degree Bayesian network. PrivSyn~\cite{zhang2021privsyn} selects many low-degree marginals and may combine selected marginals into higher-dimensional tables. Private-PGM~\cite{mckenna2019graphical} estimates a distribution from an externally chosen set of noisy statistics. These methods reconstruct a distribution from selected statistics, so conditional relationships that are not directly represented may be distorted. In our Private-PGM baseline, the selected cliques do not include the full joint distribution of requested walltime, processor count, and runtime used by the scheduler.

Several marginal pipelines also apply screening during private domain compression. PrivSyn~\cite{zhang2021privsyn} and NIST-MST~\cite{McKenna_Miklau_Sheldon_2021} use a $3\sigma$ rule on noisy one-way frequencies and combine or merge low-frequency domain values before constructing later marginals. In our setting, the histogram domain is public and fully enumerated, and the positive threshold sets already-privatized joint-cell counts below $\tau$ to zero. This can remove sparse long-runtime cells that the scheduler uses to compute conservative conditional runtime estimates.
    
\subsection{Tail-aware and Constraint-aware private data}

Prior work addresses long tails through several different mechanisms. CTAB-GAN+~\cite{zhao2024ctabganplus} applies a logarithmic transformation to long-tailed numerical columns and trains its private variant with DP-SGD. PrvTel~\cite{zhou2026prvtel} similarly applies a logarithmic transformation before Bayesian Gaussian mixture encoding to model heavy-tailed telemetry fields. Under record-level DP, it uses the relative error between the mean Top-$K$ ($K=1000$) values in the original and generated data to assess how faithfully the generated data preserve extreme upper-tail values. Other studies show that underrepresented groups can experience disproportionate utility loss and that discretization choices affect end-to-end private synthesis~\cite{ganev2022robinhood,ganev2025importance}. These approaches target marginal tail representation, sequential heavy-tail generation, subgroup utility, or private discretization. TailSafe instead studies how optional post-noise thresholding in a user-level fixed-domain HPC release affects sparse conditional runtime support and downstream scheduling behavior.  

Constraint-aware synthesizers provide a complementary approach. KAMINO~\cite{ge2021kamino} incorporates integrity constraints during private record generation, while ContextGAN~\cite{kotal2024differentially} guides generation using encoded domain knowledge. Their reported experimental results do not consider preservation of HPC conditional runtime tails or comparable backfill scheduling behavior. Likewise, private high-quantile, unknown-range estimation, and quantile-regression methods release statistics or fitted models rather than a reusable synthetic table. These methods are therefore complementary to our release-and-reuse setting.

\section{Discussion}
\label{sec:discussion}

\noindent \textbf{Implication for private trace release.} 
Based on the results above, we confirm that TailSafe maintains high-quantile coverage, which is important for predictive backfill scheduling, especially to maintain conservative operating points. Instead of using a threshold-based approach alone, we identify the problem that arises when a noise-scaled threshold is large relative to the sparse cells the downstream task requires. In our setting, the conventional $3\sigma$ threshold removes conditional upper-tail cells that predictive backfill scheduling relies on at conservative operating points. These results confirm that we should compare post-processing not only by distribution distance (i.e., similarity), but also by whether it preserves the information the downstream task uses. 

\noindent \textbf{Safety--efficiency trade-off.} 
Without changing the differential privacy guarantee or using additional privacy budget, we maintain high-quantile coverage by using a threshold-free approach, TailSafe. However, retaining sub-threshold cells also retains positive noise from empty cells, which can make a learned predictor overly conservative and increase reservation waste. Conversely, TailSafe prioritizes preserving the conditional upper tail and maintaining scheduling safety between original and synthetic traces. System administrators should therefore consider this trade-off when they want to release. Removing the threshold is therefore free for privacy purposes, but it does not necessarily improve scheduling efficiency.

\section{Conclusion}
\label{sec:conclusion}
In this paper, we identified that a $3\sigma$ post-noise threshold can remove the sparse conditional upper-tail cells, which is especially important for conservative runtime prediction in user-level differentially private HPC job traces. Evaluation on nine traces shows that the thresholded release reduces high-quantile coverage and increases reservation violations at conservative operating points in EASY backfilling, and training a runtime predictor on the thresholded release also increases its killed-job rate. TailSafe therefore avoids this failure by removing the positive threshold while preserving the same user-level $\varepsilon$ guarantee and privacy budget. These results show that private trace releases should also be evaluated using downstream scheduling metrics rather than distributional similarity alone. 

\section*{Acknowledgment}
This work was jointly supported by the National Research Foundation of Korea (NRF) grant funded by the Korea government (MSIT) (RS-2023-00283799 and RS-2026-25522474), the National Research Council of Science \& Technology (NST) grant funded by the Korea government (MSIT) (No. GTL24033-000). This research uses data that was generated from resources of the Argonne Leadership Computing Facility, which is a DOE Office of Science User Facility supported under Contract DE-AC02-06CH11357. 

\bibliography{references}
\bibliographystyle{IEEEtran}

\end{document}